\documentclass[11pt,twoside,a4paper,cmspaper,final,collab]{cms-tdr}
\def\svnVersion{bef8c58-D}\def\svnDate{2026/12/10}\def\cmsCernNoTag{CERN-EP-2026-303}\def\cmsCernDate{\today}\def\cmsMessage{Submitted to Physical Review Letters}
\begin{document}\cmsNoteHeader{HIN-26-002}

\newcommand{\Mmean}{\ensuremath{M_{\text{mean}}}\xspace}
\newcommand{\pp}{\ensuremath{\Pp\Pp}\xspace}
\newcommand{\pPb}{\ensuremath{\text{{\Pp}Pb}}\xspace}
\newcommand{\noff}{\ensuremath{N_\text{trk}^\text{offline}}\xspace}

\providecommand{\EPOS}{\textsc{epos lhc}\xspace}

\newcommand{\PLL}{\ensuremath{P_{\PGL_{1},\PGL_{2}}}\xspace}
\newcommand{\dR}{\ensuremath{\Delta R}\xspace}
\newcommand{\LApair}{\ensuremath{\PGL\PAGL}\xspace}
\newcommand{\LLpair}{\ensuremath{\PGL\PGL}\xspace}
\newcommand{\AApair}{\ensuremath{\PAGL\PAGL}\xspace}
\newcommand{\Minv}{\ensuremath{M_{\text{inv}}}\xspace}
\newcommand{\costs}{\ensuremath{\cos{\theta^{*}}}\xspace}
\newcommand{\dNdc}{\ensuremath{\rd{N}/\rd{(\costs)}}\xspace}
\newlength{\cmsTabSkip}\setlength{\cmsTabSkip}{1ex}

\ifthenelse{\boolean{cms@external}}{%
	\renewcommand{\appendixname}{End Matter}
	\providecommand{\cmsLeft}{upper\xspace}
	\providecommand{\cmsLLeft}{Upper\xspace}
	\providecommand{\cmsRight}{lower\xspace}
	\providecommand{\cmsRRight}{Lower\xspace}	
	\newcommand{\apptitle}{}
}{%
	\providecommand{\cmsLeft}{left\xspace}
	\providecommand{\cmsLLeft}{Left\xspace}
    \providecommand{\cmsRight}{right\xspace}
	\providecommand{\cmsRRight}{Right\xspace}
	\newcommand{\apptitle}{Signal extraction and systematic uncertainties for hyperon pair spin correlations in \texorpdfstring{\pp and \pPb}{pp and pPb} collisions}
}

\title{Hyperon pair spin correlations in proton-proton and proton-lead collisions at LHC energies}

\date{\today}

\abstract{
The $\LLpair$, $\LApair$, and $\AApair$ hyperon pair spin correlations (HPSCs) are measured in proton-proton (\pp) collisions at $\sqrt{s}=13\TeV$ and proton-lead (\pPb) collisions at a center-of-mass energy per nucleon pair $\sqrtsNN = 8.16\TeV$. The HPSCs are extracted from angular correlations between the hyperon decay protons and antiprotons, whose directions in the respective hyperon rest frames reflect the parent spin orientations. The data samples were collected by the CMS experiment at the LHC and correspond to integrated luminosities of 49 and 4.2\nbinv for \pp and \pPb collisions, respectively. The analysis is performed for hyperons with transverse momenta in the 0.8--6\GeV range, within pseudorapidity $\abs{\eta}<2.4$. The HPSCs are studied as functions of the pair separation \dR in the $\eta$-$\phi$ plane. Negative HPSCs are observed at small \dR for both $\LLpair$ and $\AApair$ pairs in \pp and \pPb collisions, while the $\LApair$ results are consistent with zero. The magnitude of these correlations decreases with increasing \dR and becomes consistent with zero at large separations. A comparison with measurements in \pp collisions at $\sqrt{s}=200\GeV$ reveals a different pattern of $\LApair$ HPSCs at small \dR. These results place new constraints on the interpretation of hyperon pair spin correlations and on the dynamics of spin transfer in hadronization at ultrarelativistic energies.
}

\hypersetup{
pdfauthor={CMS Collaboration},%
pdftitle={Hyperon pair spin correlations in proton-proton and proton-lead collisions at the LHC energies},
pdfsubject={CMS},
pdfkeywords={CMS, physics, spin, correlation, fragmentation, heavy ions}}

\maketitle 

Studies of spin in high-energy collisions provide a sensitive probe of quantum chromodynamics (QCD). They offer insights into the partonic dynamics and hadronization mechanisms that govern the generation and transfer of spin in particle production~\cite{Aidala:2012mv,Leader:2013jra,Ji:2004gf,Accardi:2012qut,Wilson:1974sk}. The $\PGL$ hyperon (consisting of \PQu, \PQd, and \PQs quarks) and its antiparticle are perfectly suited for such studies because the parity-violating weak decays $\PGL \to \Pp + \Pgpm$ and $\PAGL \to \Pap + \Pgpp$ relate the parent spin orientation to the angular distribution of the decay products, allowing the spin information to be inferred from the decay kinematics~\cite{Lee:1957qs}. This property has been widely used in measurements of hyperon polarization and spin transfer in high-energy collisions, showing that spin observables are sensitive to both the initial partonic structure and the subsequent evolution of the produced system, including hadronization and final-state interactions~\cite{Bunce:1976yb,HERA-B:2006rds,COMPASS:2010hbb,ZEUS:2006ugq,STAR:2009hex,STAR:2016kpm,STAR:2018yxi,STAR:2017ckg,ALICE:2019onw,ATLAS:2014ona,CMS:2025nqr}. Extending these studies to hyperon pairs introduces a qualitatively new observable, spin correlation, which is a sensitive probe of their pair production mechanism~\cite{Ellis:2011kq}.

Recent measurements by the STAR Collaboration at the BNL RHIC reported spin correlations for $\LApair$, $\LLpair$, and $\AApair$ hyperon pairs in proton-proton (\pp) collisions at $\sqrt{s}=200\GeV$~\cite{STAR:2025njp}. A significant positive correlation was observed for $\LApair$ pairs at small separation in rapidity ($y$) and azimuth ($\phi$), while the $\LLpair$ and $\AApair$ results were statistically limited and remained consistent with zero within uncertainties. The observed short-range $\LApair$ correlation was interpreted as reflecting the spin structure of a parent $\PQs\PAQs$ system associated with QCD vacuum polarization and hadronization, and was argued to be consistent with the maximum correlation expected from fully spin-aligned parent $\PQs\PAQs$ pairs in a spin-triplet state~\cite{STAR:2025njp}. Whether the short-range $\LApair$ correlation pattern reported at the RHIC persists at the \TeV-scale energies of the CERN LHC remains an open question. Furthermore, higher-precision measurements are essential to establish whether the $\LLpair$ and $\AApair$ pair combinations exhibit distinct, nonzero spin correlations.

Beyond \pp collisions, spin-related observables in ultrarelativistic heavy ion collisions have revealed nontrivial spin dynamics in particle production. Global quark polarization was predicted to arise from the large orbital angular momentum of the two heavy ions, with the polarization oriented along the angular momentum direction, which is perpendicular to the beam direction~\cite{Liang:2004ph,Gao:2007bc}. This picture was confirmed by measurements of \PGL hyperon global polarization, which established the sensitivity of hyperon spin to the vortical structure of the quark-gluon plasma medium~\cite{STAR:2017ckg,ALICE:2019onw}. Measurements of local \PGL polarization along the beam direction in nucleus-nucleus collisions further revealed sensitivity to finer structures beyond the global vortical motion~\cite{ALICE:2021pzu,STAR:2023eck}. More recently, the CMS Collaboration observed significant local \PGL polarization in proton-lead (\pPb) collisions at a center-of-mass energy per nucleon pair $\sqrtsNN = 8.16\TeV$~\cite{CMS:2025nqr}. In addition, measurements of vector meson spin alignment showed nontrivial spin structures in hadronic final states, with theoretical developments relating both vector meson alignment and hyperon pair spin correlations (HPSCs) to underlying quark-level spin correlations~\cite{STAR:2022fan,Sheng:2022wsy,Lv:2024uev,Sheng:2025puj}. In this context, HPSCs provide a complementary observable measuring correlations between the spins of produced hyperons, offering additional information on spin-dependent hyperon pair production mechanisms.

These developments motivate measurements of HPSCs at the LHC. The measurement in \pp collisions tests whether the short-range $\LApair$ correlation pattern observed at RHIC energies persists at the \TeV scale, while the \pPb system provides an opportunity to explore if these spin dynamics manifest in the denser proton-nucleus environment~\cite{CMS:2024krd}. Measurements of the $\LLpair$ and $\AApair$ pairs provide complementary information, since their correlations are not naturally associated with the hadronization of a single parent $\PQs\PAQs$ pair. A comparison among $\LApair$, $\LLpair$, and $\AApair$ pairs helps reveal whether any observed spin correlation is tied specifically to hyperon-antihyperon production or represents a broader feature of hyperon pair production. 

In this Letter, we report the first measurements at the LHC of \PGL HPSCs in \pp collisions at $\sqrt{s}=13\TeV$ and \pPb collisions at $\sqrtsNN=8.16\TeV$. The data were recorded by the CMS experiment in 2016 and 2018 for \pPb and \pp, respectively. The hyperons are reconstructed through the decays $\PGL \to \Pp + \Pgpm$ and $\PAGL \to \Pap + \Pgpp$. The HPSCs are studied for $\LLpair$,  $\LApair$, and $\AApair$ pairs as functions of the pair separation in pseudorapidity ($\eta$) and azimuth, $\dR=\sqrt{\smash[b]{(\Delta\eta)^2+(\Delta\phi)^2}}$, over a broad range of hyperon transverse momentum (\pt) and $\eta$. 
Tabulated results are provided in the HEPData record for this analysis~\cite{hepdata}.

The CMS apparatus is a multipurpose, nearly hermetic detector, designed to trigger on~\cite{CMS:2020cmk,CMS:2016ngn,CMS:2024aqx} and identify electrons, muons, photons, and (charged and neutral) hadrons~\cite{CMS:2020uim,CMS:2018rym,CMS:2014pgm}. Its central feature is a superconducting solenoid of 6\unit{m} internal diameter, providing a magnetic field of 3.8\unit{T}. Within the solenoid volume are a silicon pixel and strip tracker, a lead tungstate crystal electromagnetic calorimeter, and a brass and scintillator hadron calorimeter. Iron and quartz-fiber Cherenkov hadron forward (HF) calorimeters cover the range $2.9<\abs{\eta}<5.2$. The silicon tracker measures charged particles within the range $\abs{\eta}<2.5$.  For charged particles with $1<\pt<10\GeV$ and $\abs{\eta}<1.4$, the track resolutions are typically 1.5\% in \pt and 25--90 (45--150)\mum in the transverse (longitudinal) impact parameter ~\cite{CMS:2014pgm}.  A detailed description of the CMS detector, together with a definition of the coordinate system and the relevant kinematic variables, can be found in Refs.~\cite{CMS:2008xjf,CMS:2023gfb}.

The \pp and \pPb data samples correspond to integrated luminosities of 49 and 4.2\nbinv, respectively. The \pp data were collected during dedicated periods with a low average number of \pp interactions per bunch crossing. The event reconstruction, selection, and trigger requirements follow those described in Refs.~\cite{CMS:2014und,CMS:2016zzh,CMS:2016fnw,CMS:2018loe,CMS:2020qul}. Online, minimum bias events are selected by requiring a tower with an energy deposit above 1\GeV in at least one of the two HF calorimeters and the presence of at least one track with $\pt>0.4\GeV$ reconstructed in the pixel tracker. The events are required to contain a primary vertex (PV), defined as the reconstructed vertex with the highest number of associated tracks, within 15 (0.15)\unit{cm} of the nominal interaction point along the beam direction (in the transverse plane). 

The reconstruction and selection of \PGL hyperon candidates in \pp and \pPb collisions are identical to those described in Refs.~\cite{CMS:2014und,CMS:2016zzh,CMS:2016fnw,CMS:2018loe}. Pairs of oppositely charged tracks are selected as candidates if the transverse and longitudinal impact parameter significances with respect to the PV both exceed unity for each track of a pair. (The significance is defined as the magnitude of the impact parameter divided by its uncertainty.) These track pairs are then used to reconstruct a common secondary vertex (SV) using the Kalman vertex fit~\cite{CMS:2014pgm}. The efficiency for reconstructing tracks with low momentum and large impact parameter is improved by including all tracks that satisfy loose selection criteria~\cite{CMS:2014pgm}. In reconstructing \PGL (\PAGL) candidates, the two tracks are assigned the mass hypotheses of $\Pgpm\Pp$ ($\Pgpp\Pap$), with the higher-momentum track assigned to the (anti)proton. 

To suppress the combinatorial background, several topological selections are applied to maximize the expected signal significance, following the strategy used in earlier CMS strange hadron analyses~\cite{CMS:2014und,CMS:2016zzh,CMS:2016fnw,CMS:2018loe}. The normalized $\chi^2$ of the Kalman SV fit is required to be less than 7. The three-dimensional decay length significance, defined as the distance between the PV and SV, divided by its uncertainty, is required to exceed 5. The pointing angle $\alpha$, defined as the angle between the line connecting the PV and SV and the momentum vector of the candidate in the transverse plane, is required to satisfy $\cos\alpha > 0.999$. Based on Monte Carlo (MC) simulations, these criteria reduce the contribution of secondary \PGL particles from weak decays of \PgXm and \PgOm baryons to approximately 10\% and 1\%, respectively. The limited numbers of reconstructed \PgXm and \PgOm particles do not allow their HPSCs to be measured, and therefore no correction for this residual contribution is applied. The impact of the residual contribution of secondary \PGL baryons is evaluated by varying the decay length significance and pointing angle requirements, with the resulting variation assigned as a systematic uncertainty, as described in \appendixname~\ref{app:systematics}. Because of the short lifetime of \PGSz  baryon, \PGL hyperons from electromagnetic $\PGSz \to\PGL\PGg$ decays cannot be distinguished from directly produced \PGL hyperons by these requirements. This contribution can influence the spin correlations measured in this analysis and at the RHIC~\cite{STAR:2025njp}.

The reconstruction efficiencies for \PGL and \PAGL hyperons in \pp (\pPb) collisions are determined from MC simulations, in which particles generated with \PYTHIA8~\cite{Sjostrand:2014zea} ({\EPOS}~\cite{Pierog:2013ria}) are propagated through the CMS detector using \GEANTfour~\cite{GEANT4:2002zbu}. The efficiency is applied to each reconstructed \PGL or \PAGL candidate as a weight. 

The track multiplicity ($\noff$) is defined for each event as the number of tracks with $\abs{\eta}<2.4$ and $\pt>0.4\GeV$ that originate from the PV and satisfy the high-purity criteria of Ref.~\cite{CMS:2014pgm}. For minimum bias events without any requirement on strange hadron candidates, the average $\noff$ is about 16~(48) in \pp (\pPb) collisions. For events containing at least two reconstructed \PGL hyperon candidates, it increases to about 44 (101), reflecting a selection bias toward events with higher multiplicities. 

As the spin of a particle is not measured directly in high-energy collisions, the parity-violating weak decays $\PGL \to \Pp + \PGpm$ and $\PAGL \to \PAp + \PGpp$ are used to access the polarization, in which the momentum direction of the daughter (anti)proton is correlated with the spin of the parent hyperon~\cite{Lesnik:1975my}. To measure the spin correlation of \PGL hyperon pairs, the decay (anti)protons are boosted into the rest frames of their parent particles. The angle $\theta^{*}$ between the two boosted (anti)protons from decay of a hyperon pair is expected to follow the distribution~\cite{Gong:2021bcp,Tornqvist:1986pe,Tornqvist:1980af}
\begin{equation}
		\frac{1}{N} \frac{\rd{N}}{\rd{(\costs)}} = \frac{1}{2} \left(1 + \alpha_{1}\alpha_{2} \PLL \costs\right),
		\label{Eq: LPairDecay}
\end{equation}
where \PLL denotes the spin correlation magnitude and $\alpha_{1,2}$ are the corresponding hyperon decay parameters ($0.750\pm0.009$ for \PGL and  $-0.758\pm0.010$ for \PAGL~\cite{BESIII:2018cnd}).

\begin{figure}[!tb]
	\centering
		\includegraphics[width=0.45\textwidth]{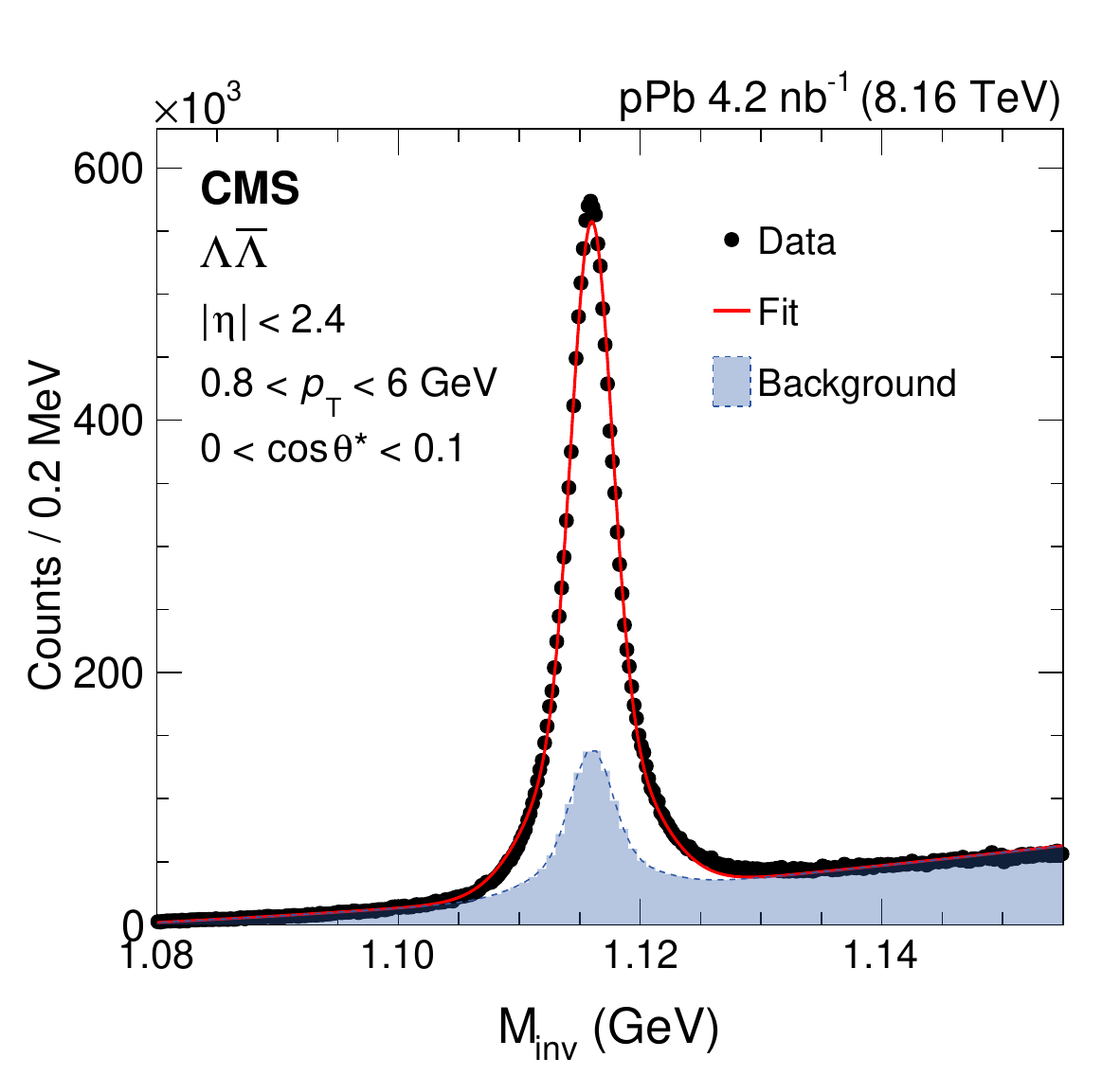}
		\includegraphics[width=0.45\textwidth]{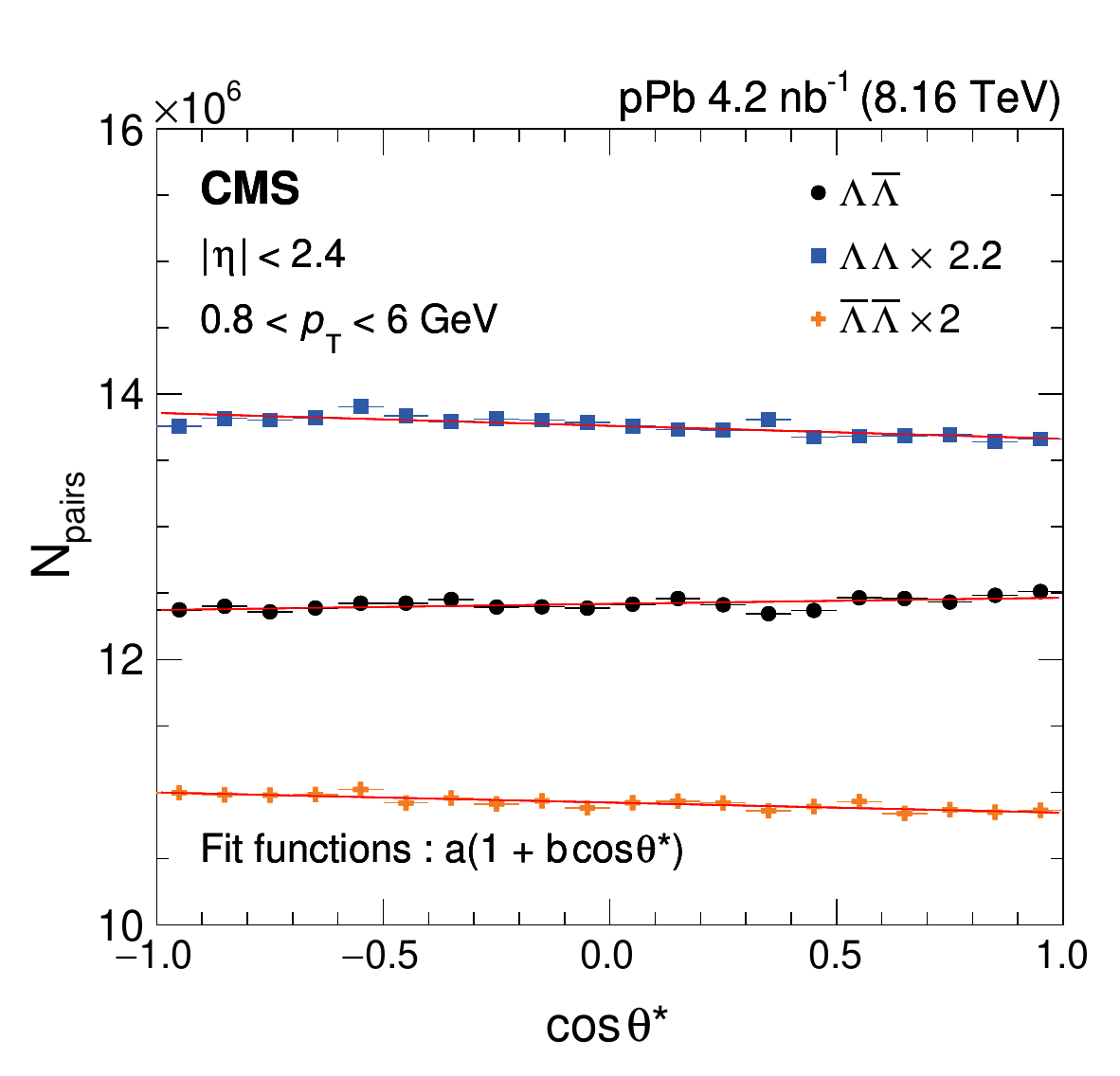}
		\caption{\cmsLLeft: One-dimensional invariant mass distribution of $\LApair$ candidate pairs, obtained by projecting the two-dimensional invariant mass distribution onto the \PGL axis. The fit result, including the signal and combinatorial background components, is shown by the red line. \cmsRRight: The acceptance-corrected \dNdc distributions for $\LLpair$, $\LApair$, and $\AApair$ pairs with $0.8 < \pt < 6\GeV$ and $\abs{\eta} < 2.4$ in \pPb collisions with the results of the fits to linear functions (red lines). The vertical bars, representing the statistical uncertainties, are typically smaller than the marker size.}
	\label{fig:costheta}
\end{figure}

The \dNdc distributions are obtained by measuring the yield of \PGL hyperon pairs in intervals of $\costs$. We build one-dimensional \dNdc distributions for each hyperon of a pair from a joint two-dimensional mass distribution of the first \vs second hyperon of a pair, as explained in detail in \appendixname~\ref{app:oned}. An example of the one-dimensional invariant mass projection for $\LApair$ candidate pairs and the fit to the sum of signal and background is shown in Fig.~\ref{fig:costheta}~\cmsLeft. The signal yield of \PGL hyperon pairs is extracted within $\Mmean \pm 5\sigma$ by subtracting the fitted background, where the mean \Mmean and RMS $\sigma$ are determined from the fit to the projected distribution. 

The detector acceptance effects on the extracted \dNdc distributions are estimated and corrected for using a mixed-event technique.  For a given \PGL hyperon candidate pair in a signal event, one of the hyperon candidates is replaced by a candidate from a random different event to form a mixed-event pair. The mixed event is required to satisfy two matching conditions with respect to the signal event: $\abs{\Delta PV_z} < 2$\unit{cm} for the PV position along the beam axis and $\abs{\Delta \noff} < 5$ for the track multiplicity. In addition, the replacement hyperon candidate is required to satisfy $\abs{\Delta \pt} < 0.1\GeV$, $\abs{\Delta \eta} < 0.1$, and $\abs{\Delta \phi} < 0.1$ relative to the original one. The \dNdc distributions for mixed-event \PGL hyperon candidate pairs are extracted using the same procedure as for the nominal selection. The acceptance-corrected \dNdc distribution is obtained by dividing the same-event distribution by the corresponding mixed-event distribution, where the mixed-event distribution is normalized such that its first bin is unity. Figure~\ref{fig:costheta}~\cmsRight shows examples of the corrected \dNdc distributions for $\LLpair$, $\LApair$, and $\AApair$ pairs with $0.8 < \pt < 6\GeV$ and $\abs{\eta}<2.4$ in \pPb collisions. Linear fits of the form $a(1+b\costs)$ are used to extract the spin correlation magnitude, where $a$ is a normalization parameter and $b=\alpha_{1}\alpha_{2}\PLL$. The spin correlation magnitude is then calculated as $\PLL = b/(\alpha_{1}\alpha_{2})$. 

The sources of systematic uncertainty in the \PLL measurements include the choice of signal and background probability density functions (PDFs) for the invariant mass fit, the vertex position, the invariant mass range used for the pair yield extraction, the mixed-event selection requirements, and the residual contributions from secondary $\PGL$ hyperons. The systematic uncertainties are found to be similar for all three $\LLpair$, $\LApair$, and $\AApair$ results, and show no significant dependence on \dR. The contributions from different sources are evaluated by varying the corresponding analysis selections, as summarized in \appendixname~\ref{app:oned}. The uncertainties quoted for the integrated and \dR-binned results are evaluated independently. 

\begin{figure}[!tb]
	\centering
	\includegraphics[width=\columnwidth]{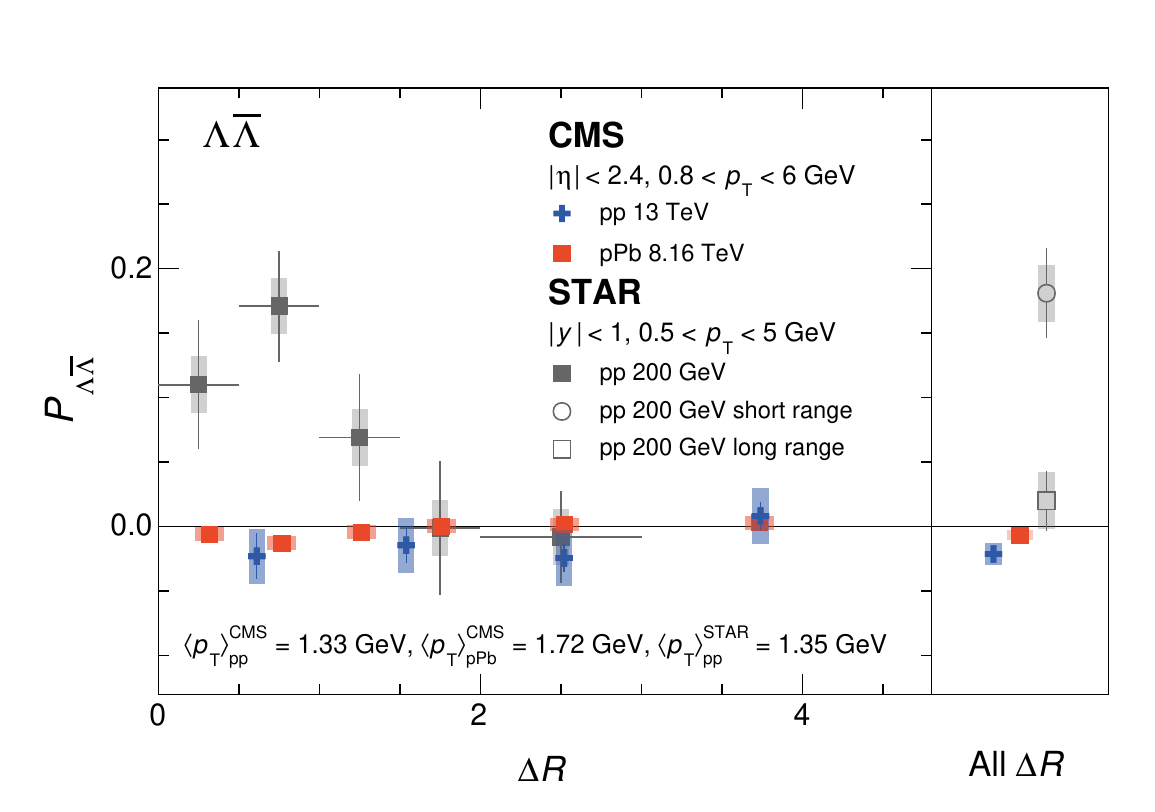}
	\caption{Spin correlation \PLL distributions as functions of \dR for $\LApair$ pairs with $0.8 < \pt < 6\GeV$ and $\abs{\eta}<2.4$ in \pp and \pPb collisions. The right panel shows the corresponding results integrated over the full \dR range. The STAR results with $\abs{y}<1$ in \pp collisions at $\sqrt{s}=200\GeV$~\cite{STAR:2025njp} are shown for comparison. The STAR short- (long-) range result is extracted from $\LApair$ pairs with $\abs{\Delta y}<0.5$ and $\abs{\Delta \phi}<\pi/3$ ($0.5<\abs{\Delta y}<2$ and/or $\pi/3<\abs{\Delta \phi}<\pi$). The vertical bars represent the statistical uncertainties while the shaded areas show the systematic ones. The CMS markers are placed at the average \dR values within each bin, while the STAR markers are placed at the bin centers.}
	\label{fig:deltaR_LA}
\end{figure}

Figure~\ref{fig:deltaR_LA} shows the spin correlation \PLL for $\LApair$ pairs with $0.8 < \pt < 6\GeV$ and $\abs{\eta}<2.4$ as a function of the pair separation \dR in \pp and \pPb collisions. Wider \dR bins are used for \pp collisions because of the smaller number of reconstructed hyperon pairs. The values in individual \dR bins are consistent with zero within the uncertainties, while the distributions show an overall tendency toward negative values. The corresponding measurement with $\abs{y}<1$ and comparable average \PGL  \pt  from the STAR Collaboration in \pp collisions at $\sqrt{s}=200\GeV$~\cite{STAR:2025njp} is shown for comparison. (For the STAR measurement, based on rapidity rather than pseudorapidity, \dR is defined as $\sqrt{\smash[b]{(\Delta y)^2 + (\Delta\phi)^2}}$.) In contrast to the CMS results, the STAR data exhibit positive \PLL values at small \dR that decrease toward zero at larger separations. The results integrated over the full \dR range are also shown in Fig.~\ref{fig:deltaR_LA}. The CMS results are negative in \pp collisions and consistent with zero within the uncertainties in pPb collisions, while STAR reported a positive value for short-range ($\abs{\Delta y}<0.5$ and $\abs{\Delta\phi}<\pi/3$) pairs and values consistent with zero for long-range ($0.5<\abs{\Delta y}<2.0$ and/or $\pi/3<\abs{\Delta\phi}<\pi$) pairs. The different behavior observed by CMS and STAR indicates that the interpretation of $\LApair$ HPSCs is not yet fully established, indicating a pronounced energy dependence that must be accounted for in theoretical models.

\begin{figure}[!tbh]
	\centering
		\includegraphics[width=0.45\textwidth]{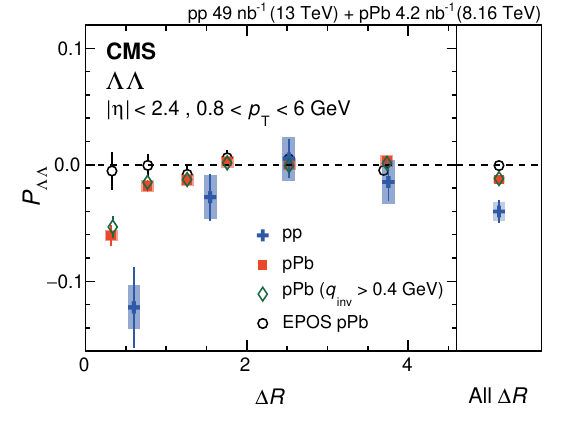}
		\includegraphics[width=0.45\textwidth]{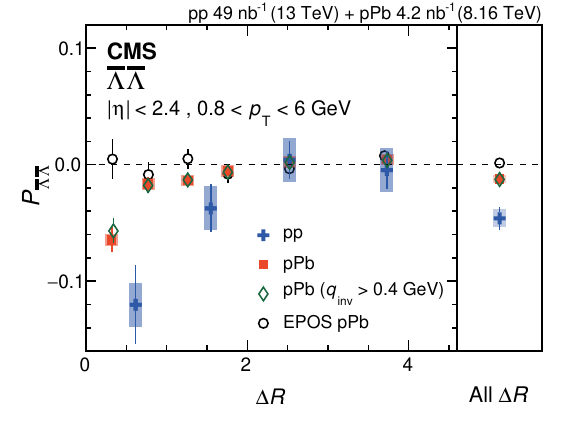}
	\caption{
	The \PLL values as functions of \dR for $\LLpair$ (\cmsLeft) and $\AApair$ (\cmsRight) pairs with $0.8 < \pt < 6\GeV$ and $\abs{\eta}<2.4$ in \pp and \pPb collisions. The \cmsRight panel shows the corresponding results integrated over the full \dR range. The results for \pPb collisions with an additional requirement of $q_{\text{inv}} > 0.4\GeV$ are also shown. The corresponding \EPOS results are included for comparison. The vertical bars represent statistical uncertainties while the shaded bands represent systematic uncertainties. The markers are placed at the average \dR values of the pairs within each bin.}
	\label{fig:ResultdR}
\end{figure}

Figure~\ref{fig:ResultdR} shows the \PLL values as functions of \dR for $\LLpair$ and $\AApair$ pairs with $0.8 < \pt < 6\GeV$ and $\abs{\eta}<2.4$ in \pp and \pPb collisions. Negative \PLL values are observed at small \dR in both collision systems. The magnitude of \PLL decreases with increasing \dR and becomes consistent with zero within uncertainties at large separations. The \PLL values integrated over the full \dR range are also shown in Fig.~\ref{fig:ResultdR} and are found to be negative for both $\LLpair$ and $\AApair$ pairs. Comparing the two collision systems, the magnitude of \PLL tends to be larger in \pp than in \pPb collisions, particularly at small \dR. The corresponding results from the \EPOS event generator, which does not incorporate HPSCs, are shown in the same figure. They are consistent with zero over the full \dR range, providing a baseline expectation in the absence of spin-dependent effects.

One possible contribution to the observed behavior at small \dR arises from short-range effects in hyperon production, including spatial femtoscopy effects governed by Fermi--Dirac quantum statistics (also known as Hanbury-Brown--Twiss, or HBT, correlations in hadronic collisions)~\cite{ALICE:2015tra,CMS:2011nlc,STAR:2004qya,CMS:2023jjt}. To investigate whether the observed behavior is driven by pairs with small relative momentum, where identical-fermion quantum statistics are expected to be most pronounced, an additional requirement of $q_{\text{inv}} > 0.4\GeV$ is applied, where $q_{\text{inv}} = \sqrt{\smash[b]{-(p_{1} - p_{2})^{2}}}$ denotes the invariant relative momentum of the pair, with $p_{1}$ and $p_{2}$ being the four-momenta of the two hyperons. This value corresponds to the upper limit of the low relative momentum region studied in the $\LLpair$ femtoscopy measurement of Ref.~\cite{CMS:2023jjt}. The results, shown in Fig.~\ref{fig:ResultdR}, are found to be consistent with those obtained without this requirement, indicating that the observed spin correlation pattern is not dominated by pairs in the lowest relative momentum region.

In summary, the spin correlations of $\LApair$, $\LLpair$, and $\AApair$ pairs with transverse momenta in the 0.8--6\GeV range, within pseudorapidity $\abs{\eta}<2.4$, have been measured in proton-proton collisions at $\sqrt{s}=13\TeV$ and proton-lead collisions at a center-of-mass energy per nucleon pair $\sqrtsNN=8.16\TeV$ with the CMS detector. Negative spin correlation magnitude values (\PLL) are observed at small hyperon pair separation in the $\eta$-$\phi$ space (\dR) for the $\LLpair$ and $\AApair$ pairs, while the $\LApair$ results are closer to zero. The magnitude of \PLL decreases with increasing \dR and becomes consistent with zero at large \dR. The \PLL values integrated over the full \dR range are negative for all three pair combinations. Larger \PLL values are observed in proton-proton than in proton-lead collisions, particularly at small \dR. Results obtained with an additional requirement excluding pairs with small relative four-momentum are consistent with those without this requirement, indicating that the observed behavior is not dominated by identical-particle quantum statistics. A comparison with the corresponding measurement in proton-proton collisions at $\sqrt{s}=200\GeV$ reveals a different pattern for the $\LApair$ spin correlations at small \dR. These results place new constraints on the interpretation of hyperon pair spin correlations and on the dynamics of spin transfer in hadronization at ultrarelativistic energies.

\begin{acknowledgments}
We congratulate our colleagues in the CERN accelerator departments for the excellent performance of the LHC and thank the technical and administrative staffs at CERN and at other CMS institutes for their contributions to the success of the CMS effort. In addition, we gratefully acknowledge the computing centers and personnel of the Worldwide LHC Computing Grid and other centers for delivering so effectively the computing infrastructure essential to our analyses. Finally, we acknowledge the enduring support for the construction and operation of the LHC, the CMS detector, and the supporting computing infrastructure provided by the following funding agencies: SC (Armenia), BMFWF and FWF (Austria); FNRS and FWO (Belgium); CNPq, CAPES, FAPERJ, FAPERGS, and FAPESP (Brazil); MES and BNSF (Bulgaria); CERN; CAS, MoST, and NSFC (China); MINCIENCIAS (Colombia); MSES and CSF (Croatia); RIF (Cyprus); SENESCYT (Ecuador); ERC PRG and PSG, TARISTU24-TK10 and MoER TK202 (Estonia); Academy of Finland, MEC, and HIP (Finland); CEA and CNRS/IN2P3 (France); SRNSF (Georgia); BMFTR, DFG, and HGF (Germany); GSRI (Greece); MATE and NKFIH (Hungary); DAE and DST (India); IPM (Iran); SFI (Ireland); INFN (Italy); MSIT and NRF (Republic of Korea); MES (Latvia); LMTLT (Lithuania); MOE and UM (Malaysia); BUAP, CINVESTAV, CONACYT, LNS, SEP, and UASLP-FAI (Mexico); MOS (Montenegro); MBIE (New Zealand); PAEC (Pakistan); MSHE, NSC, and NAWA (Poland); FCT (Portugal);  MESTD (Serbia); MICIU/AEI, PCTI, Comunidad de Madrid, and Xunta de Galicia (Spain); MOSTR (Sri Lanka); Swiss Funding Agencies (Switzerland); NSTC (Taiwan); MHESI (Thailand); TUBITAK and TENMAK (T\"{u}rkiye); NASU (Ukraine); STFC (United Kingdom); DOE and NSF (USA).
\end{acknowledgments}\section*{Data availability} Release and preservation of data used by the CMS Collaboration as the basis for publications is guided by the  \href{https://doi.org/10.7483/OPENDATA.CMS.1BNU.8V1W}{CMS data preservation, re-use and open access policy}.
\bibliography{auto_generated}

\appendix
\section{\apptitle}
\subsection{Building one-dimensional templates\label{app:oned}}
\begin{figure}[!hbt]
	\centering
	     \includegraphics[width=0.8\columnwidth]{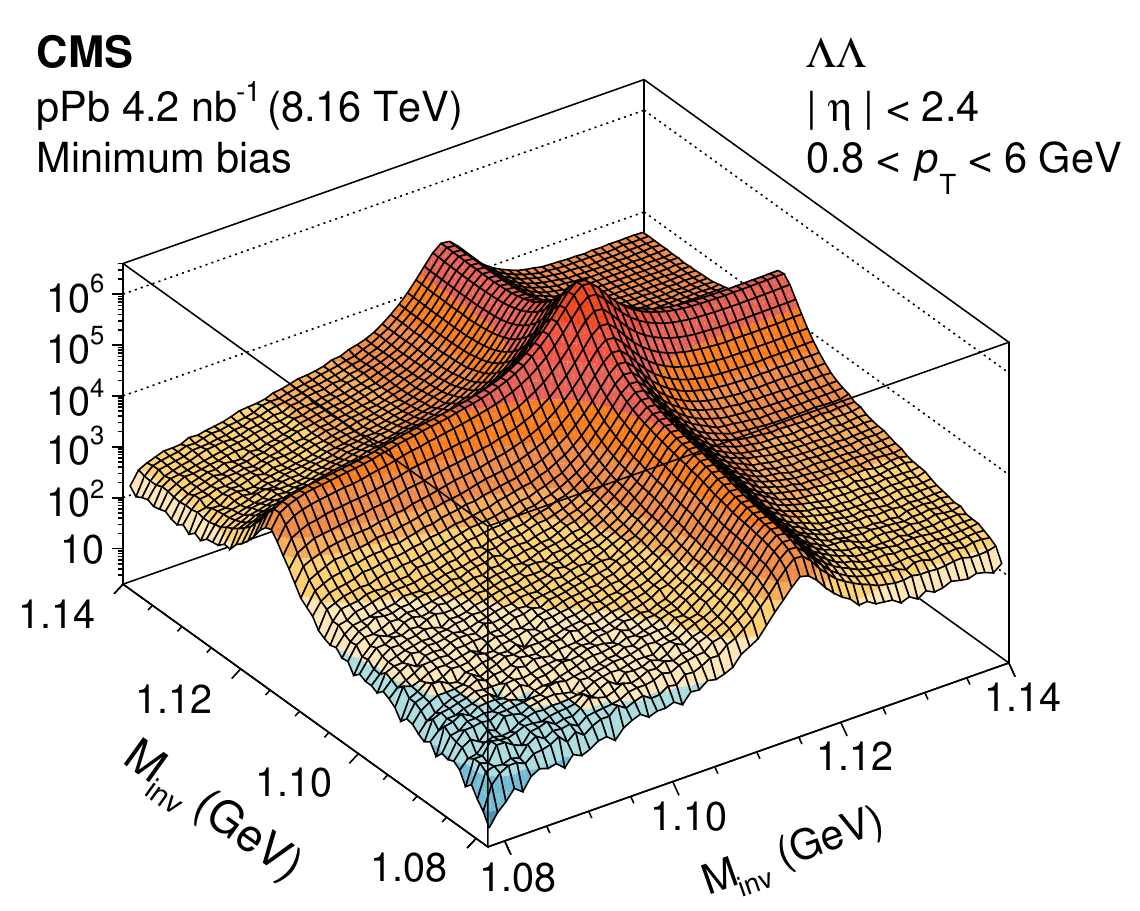}
	\caption{The two-dimensional invariant mass distributions of the two $\PGL$ candidates in the $\LLpair$ candidate pairs with $0.8 < \pt < 6\GeV$ and $\abs{\eta} < 2.4$ in 8.16\TeV \pPb collisions.}
	\label{fig:invmass2D}
\end{figure}

The \dNdc distributions are obtained by measuring the yield of \PGL hyperon pairs in intervals of $\costs$. Figure~\ref{fig:invmass2D} shows an example of the two-dimensional (2D) invariant mass (\Minv) distributions of the two $\PGL$ candidates in $\LLpair$ candidate pairs with $0.8 < \pt < 6\GeV$ and $\abs{\eta} < 2.4$ in \pPb collisions. The 2D \Minv distribution is a sum of four components: signal $\PGL_1$-$\PGL_2$, peaking backgrounds $\PGL_1$-$C_2$ and $C_1$-$\PGL_2$, and a nonpeaking background $C_1$-$C_2$, where subscripts 1 and 2 correspond to the $x$ and $y$ axes of the 2D plot and $C_i$ denotes the combinatorial background for candidate $i$. For identical hyperon pairs, each pair is entered with both axis assignments, with weights adjusted to avoid double counting, so that the 2D distribution is symmetric under interchange of the axes.

The signal extraction is performed in several steps. First, the 2D invariant mass distribution is projected onto each mass axis over the full analysis range of the other candidate. Each projection is fitted with the sum of two Gaussian functions with a common mean for the signal and a combinatorial background parameterized as $Aq^{1/2}+Bq^{3/2}$, where $A$ and $B$ are fit parameters, $q = \Minv - (M_{\PGp}+M_{\Pp})$~\cite{CMS:2019isl}, and $M_{\PGp}$ and $M_{\Pp}$ are the charged-pion and proton masses, respectively. Denoting the fitted signal and background contributions for candidate $i$ by $S_i(M_i)$ and $C_i(M_i)$, where $M_i$ is its invariant mass and $i=1,2$, the 2D model is
\begin{equation}
F(M_1,M_2) = D[S_1(M_1)+C_1(M_1)][S_2(M_2)+C_2(M_2)],
\label{eq:mass_model}
\end{equation}
where $D$ is an overall normalization. The product form assumes that the invariant mass of the two candidates in a pair are independent. Using this extraction procedure, we correctly account for the peaking part of the background under the signal peak.

The corresponding one-dimensional model is
\begin{equation}
g_i(M_i) = \int_{a_j}^{b_j} F(M_1,M_2)\,\rd{M_j},
\qquad j\ne i,
\label{eq:mass_projection}
\end{equation}
where $a_j$ and $b_j$ are the lower and upper mass-selection limits for the other candidate ($j$). The data are projected by summing over the same interval, and the resulting distribution is fitted directly with $g_i(M_i)$.

\subsection{Systematic uncertainties\label{app:systematics}}
The uncertainty associated with the signal invariant mass PDF is estimated by replacing the nominal double-Gaussian function with a triple-Gaussian function (with a common mean), while the background PDF is varied by using second- and third-order polynomials. The PV-dependence of the detector acceptance is evaluated by comparing the values obtained from events with $\abs{PV_z}<3$ and $3<\abs{PV_z}<15\cm$. The uncertainty related to the invariant mass range for the pair yield extraction is studied by varying the selection window from $\Mmean \pm 5\sigma$ to $\pm 4.5\sigma$ and $\pm 5.5\sigma$. The mixed-event correction is validated by varying the matching requirements for the event mixing. Tighter (looser) selections are applied with $\abs{\Delta PV_z} < 1~(2)$\unit{cm}, $\abs{\Delta \noff} < 3~(5)$, $\abs{\Delta \pt} < 0.08~(0.12)\GeV$, $\abs{\Delta \eta} < 0.08~(0.12)$, and $\abs{\Delta \phi} < 0.08~(0.12)$. The uncertainty from secondary $\PGL$ hyperons is evaluated by loosening the decay length significance and pointing angle requirements for the candidate reconstruction to 2.5 and 0.997, respectively, which increases the secondary hyperon fraction. For the $\LApair$ results, an additional uncertainty is assigned due to the asymmetry of the 2D invariant mass distribution, estimated by comparing the results obtained using projections onto the \PGL and \PAGL axes. 
The resulting variations are taken as the systematic uncertainties. For the results integrated over the full \dR range, the systematic uncertainties are evaluated independently using the corresponding integrated distributions rather than obtained by combining the uncertainties from individual \dR bins. The signal extraction procedure is validated using \EPOS~\cite{Pierog:2013ria} \pPb events, where the extracted \PLL values are consistent with the generator-level expectations. Possible residual detector effects are further investigated by measuring spin correlations for \PKzS candidates using the same procedure, yielding results consistent with zero, as expected for a spin-0 particle. These studies provide no evidence for detector- or reconstruction-induced spin correlation signals. The uncertainties are summarized in Table~\ref{tab:syst}.

\begin{table}[htbp]
\centering
\topcaption{Systematic uncertainties in the \PLL values for the integrated results and for results binned in \dR in \pp and \pPb collisions.}
\label{tab:syst}
\begin{scotch}{lcc{c}@{\hspace*{5pt}}cc}
Source & \multicolumn{2}{c}{Integrated}
	   &
       & \multicolumn{2}{c}{\dR binned} \\
       & \multicolumn{2}{c}{\PLL ($10^{-3}$)}
	   &
       & \multicolumn{2}{c}{\PLL ($10^{-3}$)} \\[3pt]
\cline{2-3}\cline{5-6}
       & \pp & \pPb && \pp & \pPb \\[0.1cm]
\hline
Signal PDF                   & 1.0 & 1.0 && 3.0  & 1.0 \\
Background PDF               & 6.0 & 1.0 && 6.0  & 2.0 \\
Vertex position              & 2.0 & 1.5 && 10.0 & 2.0 \\
Mass window                  & 3.0 & 1.2 && 8.0  & 2.8 \\
Mixed-event selection        & 3.0 & 1.0 && 7.0  & 2.0 \\
Secondary $\PGL$ hyperons     & 1.0 & 2.0 && 10.0 & 2.0 \\
2D projection (\LApair only)  & 4.0 & 1.6 && 10.0 & 2.0 \\[\cmsTabSkip]
Total $\LLpair$, $\AApair$    & 7.8 & 3.3 && 19.0 & 5.0 \\
Total $\LApair$              & 8.7 & 3.6 && 24.0 & 5.4 \\
\end{scotch}
\end{table}
\cleardoublepage \section{The CMS Collaboration \label{app:collab}}\begin{sloppypar}\hyphenpenalty=5000\widowpenalty=500\clubpenalty=5000\cmsinstitute{Yerevan Physics Institute, Yerevan, Armenia}
{\tolerance=6000
A.~Belyaev\cmsorcid{0000-0003-1692-1173}, A.~Gevorgyan\cmsorcid{0000-0003-2751-9489}, A.~Hayrapetyan, A.~Tumasyan\cmsAuthorMark{1}\cmsorcid{0009-0000-0684-6742}
\par}
\cmsinstitute{Institut f\"{u}r Hochenergiephysik, Vienna, Austria}
{\tolerance=6000
P.S.~Hussain\cmsorcid{0000-0002-4825-5278}, M.~Sonawane\cmsorcid{0000-0003-0510-7010}
\par}
\cmsinstitute{Marietta Blau Institute for Particle Physics, Vienna, Austria}
{\tolerance=6000
W.~Adam\cmsorcid{0000-0001-9099-4341}, L.~Benato\cmsorcid{0000-0001-5135-7489}, T.~Bergauer\cmsorcid{0000-0002-5786-0293}, M.~Dragicevic\cmsorcid{0000-0003-1967-6783}, S.~Gundacker\cmsorcid{0000-0003-2087-3266}, A.K.~Guven\cmsorcid{0009-0004-5670-5138}, M.~Jeitler\cmsAuthorMark{2}\cmsorcid{0000-0002-5141-9560}, N.~Krammer\cmsorcid{0000-0002-0548-0985}, A.~Li\cmsorcid{0000-0002-4547-116X}, D.~Liko\cmsorcid{0000-0002-3380-473X}, M.~Matthewman, A.~Pfeiffer\cmsorcid{0000-0001-5328-448X}, J.~Schieck\cmsAuthorMark{2}\cmsorcid{0000-0002-1058-8093}, R.~Sch\"{o}fbeck\cmsAuthorMark{2}\cmsorcid{0000-0002-2332-8784}, M.~Shooshtari\cmsorcid{0009-0004-8882-4887}, N.~Van~Den~Bossche\cmsorcid{0000-0003-2973-4991}, W.~Waltenberger\cmsorcid{0000-0002-6215-7228}, C.E.~Wulz\cmsAuthorMark{2}\cmsorcid{0000-0001-9226-5812}
% ...
\par}
$^{1}$Also at Yerevan State University, Yerevan, Armenia\\
$^{2}$Also at Technische Universit\"{a}t Wien, Vienna, Austria\\
% ...
\end{sloppypar}
\end{document}